\documentclass[a4paper,11pt]{article}

\usepackage{graphicx}% http://ctan.org/pkg/graphicx

\usepackage{fullpage}
\usepackage{libertine}
\usepackage{color}

\usepackage[ruled,vlined]{algorithm2e}
\SetArgSty{textrm}

\usepackage{amsmath,amsfonts,amssymb,amsthm,mathtools}
\usepackage{xfrac}

\usepackage[breaklinks=true]{hyperref}
\usepackage[svgnames]{xcolor}
\usepackage[capitalise,nameinlink]{cleveref}
\hypersetup{colorlinks={true},linkcolor={DarkBlue},citecolor=[named]{DarkGreen}}

\usepackage{natbib}%\usepackage[numbers]{natbib}/
\usepackage{authblk}

\usepackage{subcaption}
\usepackage{enumitem}
\usepackage{mdframed}

\usepackage{tikz}  %needed for \textcolor as well as tikz
\usetikzlibrary{arrows}
\usetikzlibrary{patterns,snakes}
\usetikzlibrary{decorations.shapes}
\tikzstyle{overbrace text style}=[font=\tiny, above, pos=.5, yshift=5pt]
\tikzstyle{overbrace style}=[decorate,decoration={brace,raise=5pt,amplitude=3pt}]
\usetikzlibrary{shapes.geometric}

\newtheorem{theorem}{Theorem}[section]
\newtheorem{corollary}[theorem]{Corollary}

\newtheorem{lemma}[theorem]{Lemma}

\theoremstyle{definition}
\newtheorem{remark}[theorem]{Remark}
\newtheorem*{comment*}{Comment}

\newcommand{\bv}{\mathbf{v}}

\newcommand{\SW}{\operatorname{SW}}
\newcommand{\OPT}{\operatorname{OPT}}
\newcommand{\topi}{\operatorname{top}}
\newcommand{\dist}{\operatorname{dist}}
\newcommand{\E}{\mathbb{E}}
\newcommand{\Prb}{\mathbb{P}}

\newcommand{\calM}{\mathcal{M}}

\newcounter{mechanism}
\newenvironment{mechanism}[1]{%
  \begin{mdframed}
  \refstepcounter{mechanism}%
  \noindent\textbf{Mechanism \themechanism.}\enspace
  \textbf{#1}\par\smallskip
  \begin{enumerate}[leftmargin=2.15em,itemsep=2pt,topsep=3pt]
}{%
  \end{enumerate}
  \end{mdframed}
}

\title{\bf Optimal Query-Distortion Tradeoffs \\ for Matching and Voting}
\author[1,2]{Georgios Amanatidis}
\affil[1]{Athens University of Economics and Business, Greece}
\affil[2]{Archimedes, Athena Research Center, Greece}
\author[3]{Aris Filos-Ratsikas}
\affil[3]{Imperial College London, United Kingdom}
\author[4]{Alexandros A. Voudouris}
\affil[4]{University of Southern Denmark, Denmark}

\date{}

\begin{document}

\allowdisplaybreaks

\maketitle

\begin{abstract}
We study the fundamental problems of one-sided matching and single-winner voting, with the goal of determining how much additional information beyond the ordinal preferences of the agents is needed to approximately maximize social welfare. We resolve a long-standing open question for both problems by showing that a logarithmic number of value queries per agent is necessary and sufficient to achieve constant distortion using deterministic mechanisms. We also investigate the effect of randomization in one-sided matching and characterize the optimal distortion, up to constant factors, for any number $k\ge1$ of queries per agent. Our characterization shows that randomization can substantially improve the distortion achievable with a constant number of queries, but does not reduce the asymptotic number of queries necessary to achieve constant distortion.
\end{abstract}

\section{Introduction}\label{sec:intro}
A fundamental problem in computational social choice is to make decisions on behalf of a set of agents based on their preferences over alternative outcomes. Two prominent examples are \emph{one-sided matching}, where the goal is to assign $n$ items to $n$ agents so that each agent receives a distinct item, and \emph{single-winner voting}, where the goal is to select a single winner among $m$ candidates. In such problems, decisions are typically based on ordinal information provided by the agents, most often in the form of rankings. While such information is easy for agents to communicate, it does not capture their underlying cardinal values for the alternatives. This can lead to a loss of efficiency when the objective is to maximize \emph{social welfare}, the total value that the agents derive from the chosen outcome. To quantify the worst-case loss in social welfare caused by this lack of information, \citet{PR06} introduced the notion of \emph{distortion}, defined as the worst-case ratio, over all cardinal values consistent with the reported rankings, between the optimal social welfare and the (expected) social welfare of the outcome chosen by the mechanism.

To overcome the limitations of purely ordinal mechanisms, \citet{ABFV21} initiated the study of mechanisms that, in addition to the rankings of the agents, have limited access to their underlying values via \emph{queries}, each of which reveals the exact value of an agent for a chosen alternative. Such mechanisms exhibit a natural trade-off between the number of queries per agent and the achievable distortion. At one extreme, querying every agent for every alternative reveals all values and allows us to maximize social welfare exactly. At the other extreme, without any queries, we are back to the purely ordinal setting, where the distortion can be very high. The central question then becomes how many queries per agent are necessary and sufficient to achieve constant distortion.

This question has been studied extensively in both settings. For voting, \citet{ABFV21} designed a mechanism that achieves constant distortion using $O(\log^2 m)$ queries per agent, whereas \citet{CF26} showed that any deterministic mechanism must make $\Omega(\log m)$ queries to achieve constant distortion.
For matching, \citet{ABFV22} similarly showed that $O(\log^2 n)$ queries suffice for constant distortion. Subsequent work focused on mechanisms that make a small number of queries. In particular, \citet{ABFV24} established asymptotically optimal distortion bounds for deterministic two-query matching mechanisms with unrestricted valuations, while \citet{ES25} showed asymptotically optimal distortion bounds for deterministic matching and voting mechanisms for any fixed number of queries. However, these results leave open the question of how many queries are needed to achieve constant distortion. For example, the voting mechanism of \citet{ES25} achieves distortion $O(k\,m^{1/k})$ using $k$ queries, which is asymptotically optimal for any constant $k$ but only $O(\log m)$ when $k=\Theta(\log m)$. For both settings, it has been conjectured~\citep{ABFV21,ABFV22} that a logarithmic number of queries suffices to achieve constant distortion.

\subsection{Our Contribution}
We confirm this conjecture for both settings without imposing any normalization assumptions on the valuations of the agents.

\medskip\noindent\textbf{One-sided matching.}
We design a deterministic mechanism that, for any integer $k\ge2$, makes at most $k$ queries per agent and achieves distortion at most $1+r_k$, where $r_k\ge1$ is the unique solution to $(r_k-1)r_k^{k-1}=n-2$. In particular, the mechanism achieves distortion at most $2+(n-2)^{1/k}$, and for any constant $\varepsilon>0$, distortion at most $2+\varepsilon$ using $O(\log n)$ queries per agent. The bound $2+(n-2)^{1/k}$ improves the $O(k\,n^{1/k})$ bound of \citet{ES25} by a factor of $k$ and is asymptotically optimal for every constant $k$, given the $\Omega(n^{1/k})$ lower bound of \citet{ABFV22}.
For randomized mechanisms, we characterize the optimal distortion, up to constant factors, as a function of the number of queries per agent $k\ge1$, showing that it is
\begin{align*}
\Theta\left(\frac{\log n}{k\log\left(1+\frac{\log n}{k}\right)}\right).
\end{align*}
In particular, even with a single query per agent, randomization reduces the optimal distortion from $\Theta(n)$ to $\Theta(\log n/\log\log n)$, and the latter is also the optimal randomized distortion for any constant number of queries. Thus, although randomization substantially improves the distortion when few queries are available, our characterization shows that any mechanism (deterministic or randomized) must make $\Omega(\log n)$ queries per agent to achieve constant distortion.

\medskip\noindent\textbf{Single-winner voting.}
We design a deterministic mechanism that, for any constant $\varepsilon>0$, achieves distortion at most $1+\varepsilon$ using $O(\log m)$ queries per agent. Together with the lower bound of \citet{CF26}, this establishes that $\Theta(\log m)$ queries are necessary and sufficient for deterministic mechanisms to achieve constant distortion.

\medskip\noindent\textbf{Our techniques.}
A common ingredient of our mechanisms for both problems is the use of geometric thresholds. Previous mechanisms that achieve constant distortion in these settings~\citep{ABFV21,ABFV22} use geometric thresholds together with binary search to estimate the values of the agents for the alternatives. This approach requires logarithmically many thresholds and logarithmically many queries per threshold. Our mechanisms avoid this multiplicative overhead by exploiting the structure of the respective problems.
For matching, rather than estimating the values of the agents for all items, we gradually construct a matching by processing a decreasing sequence of thresholds. At each threshold, it suffices to query the value of each unmatched agent for her favorite available item, and to match the agent to this item if the value is sufficiently large. The resulting matching satisfies a maximality property that allows us to bound the welfare of an optimal matching in terms of the welfare of the matching constructed by the mechanism. In the randomized case, we use independent random shifts of the threshold sequence for each agent, which allows us to improve the distortion when the number of queries is small. Our lower bounds are based on instances in which all agents have the same ranking over the items, and the items are partitioned into blocks of geometrically increasing size. By carefully choosing the values of the agents for these blocks, we show that a mechanism cannot obtain enough information about a welfare-maximizing matching unless it makes many queries.

In contrast to matching, where the mechanism gradually commits to agent-item pairs, in voting every alternative must remain a potential winner throughout the execution of the mechanism. The key insight is that it suffices to approximate the social welfare of each alternative without accurately estimating the value of every agent for every alternative. Thus, instead of identifying exactly which alternatives an agent values at or above each threshold, we search her ranking to maintain two prefixes: alternatives in the shorter prefix are known to meet the threshold, those outside the longer prefix are known not to meet it, and those in between remain uncertain. Based on the information obtained from these searches, we maintain two scores for each alternative, one providing a lower bound on its social welfare and the other accounting for the uncertainty about its welfare. By assigning weights to the alternatives based on these scores and using them to guide our searches, we can control the uncertainty through a potential function argument. The same potential function also allows us to bound the total number of queries per agent across all thresholds.

\subsection{Further Related Work}
The literature on distortion is extensive; we refer the reader to the survey of \citet{AFSV21} for an overview. In the utilitarian setting, tight distortion bounds for purely ordinal mechanisms have been established for voting settings~\citep{CP11,CNPS17,BCHLPS15,EKPS24} and one-sided matching~\citep{FFZ14,ABFV22}. Both problems have also been studied in the learning-augmented framework, where a mechanism has access to possibly incorrect predictions about the underlying values of the agents in addition to their ordinal preferences~\citep{FKV26}.

Value queries have also been considered in the context of stable matchings~\citep{FK26}. Several alternative approaches to eliciting additional information have been explored in the literature. These include comparison queries, which ask whether the value of an agent for an alternative is at least a given multiple of her value for another alternative~\citep{ABFV21}, binary threshold queries, which ask whether the value of an agent for a particular alternative exceeds a given threshold~\citep{MML21}, and threshold approvals, which reveal the sets of alternatives that an agent values above a single threshold~\citep{BNPS21,BDG18,ELS23} or multiple thresholds~\citep{LV25,LNV26}. More generally, the tradeoff between distortion and the amount of information communicated by the agents has been studied through alternative voting formats, communication protocols, and truncated rankings~\citep{CP11,MSW20,BHLS22}.

There is also an extensive line of work on settings where agents and alternatives are embedded in a common metric space and the objective is to minimize an aggregate function of the distances between them. In particular, metric distortion has been studied in voting~\citep{ABEPS18,AP17,GHS20,PS21,CR22,KK22,CRWW24,CSV22}, as well as in matching~\citep{ACR23,FGLRV25,CHHHR26}, graph optimization problems~\citep{AA18}, and clustering~\citep{BCFRSS24}.

\section{Preliminaries}\label{sec:model}
Let $N$ be a set of $n$ \emph{agents} and $A$ a set of $m\ge2$ \emph{alternatives}. Each agent $i\in N$ has a \emph{valuation function} $v_i:A\to\mathbb{R}_{\ge0}$ and a complete ranking $\succ_i$ of the alternatives that is consistent with $v_i$. In particular, for any $a,b\in A$, $a\succ_i b$ implies $v_i(a)\ge v_i(b)$. The rankings are strict, but the underlying values may be tied. We write $\bv=(v_i)_{i\in N}$ for the \emph{valuation profile}, $\succ=(\succ_i)_{i\in N}$ for the \emph{ordinal profile}, and $\topi(i)$ for the top-ranked alternative of agent $i$. Given a valuation profile $\bv$, we write $\SW_\bv(x)$ for the \emph{social welfare} of an outcome $x$, defined as the total value of the agents for $x$. We denote by $\OPT(\bv)$ the maximum social welfare over all feasible outcomes. 

A \emph{mechanism} $\calM$ takes as input an ordinal profile $\succ$ and may ask \emph{value queries}. Such a query asks for the value $v_i(a)$ of an agent $i$ for an alternative $a$. Queries are adaptive in the sense that they may depend on the answers to previous queries. A randomized mechanism may randomize both its queries and its output. A mechanism is a $k$-query mechanism if, on every input and for every realization of its internal randomness, it asks at most $k$ value queries to each agent. We write $\calM(\bv,\succ)$ for the outcome returned by $\calM$ when given $\succ$ as input and when queries are answered according to $\bv$. Its \emph{distortion} is
\begin{align*}
\dist(\calM)=\sup_{(\bv,\succ)}\frac{\OPT(\bv)}{\E[\SW_\bv(\calM(\bv,\succ))]},
\end{align*}
where the supremum ranges over all valuation profiles $\bv$ and all ordinal profiles $\succ$ consistent with $\bv$, and the expectation is over the mechanism's internal randomness, if any. We define the ratio to be $1$ when $\OPT(\bv)=0$, and $\infty$ when $\OPT(\bv)>0$ but the expected welfare is zero.

For the mechanisms we construct, we fix an order $\prec$ of the agents and an order of the alternatives, both independent of the input. Unless stated otherwise, agents are processed according to $\prec$ and ties are broken according to the corresponding fixed orders. For any positive integer $t$, we use $[t]$ to denote the set $\{1,\ldots,t\}$.

\section{One-Sided Matching}\label{sec:matching}
In one-sided matching, the $m=n\ge2$ alternatives correspond to \emph{items} that must be assigned to the agents. In particular, the goal is to compute a perfect \emph{matching} $M$ that assigns a distinct item to each agent. Let $M(i)$ be the item assigned to agent $i$. Given a valuation profile $\bv$, the social welfare of $M$ is
\begin{align*}
\SW_\bv(M)=\sum_{i\in N}v_i(M(i)).
\end{align*}
For any possible agent-item edge $e=(i,a)$, we write $v(e)=v_i(a)$, so that the social welfare of any (possibly partial) matching $M$ can also be expressed as $\SW_\bv(M)=\sum_{e\in M}v(e)$. We typically denote a welfare-maximizing perfect matching by $M^\star(\bv)$, and thus $\OPT(\bv)=\SW_\bv(M^\star(\bv))$. Whenever our mechanisms construct partial matchings, these are completed by pairing the remaining agents and items according to fixed orders.

\subsection{Deterministic Upper Bound}
\label{sec:det-upper}

Since the optimal distortion with one value query per agent is already known to be $\Theta(n)$~\citep{ABFV22}, we focus on the case $k\ge2$. We present a deterministic mechanism that makes at most $k$ value queries per agent. It uses geometric thresholds, each obtained by dividing the previous threshold by a factor $r_k\ge1$. To minimize the distortion bound established below, we choose this factor to satisfy
\begin{equation}
  (r_k-1)\,r_k^{k-1}=n-2.
  \label{eq:rlambda}
\end{equation}
To see that $r_k$ is well-defined, observe that the function $(r-1)r^{k-1}$ is continuous and strictly increasing on $[1,\infty)$, equals $0$ at $r=1$, and tends to infinity as $r\to\infty$. Hence, the equation has exactly one solution in this interval, with $r_k=1$ if and only if $n=2$.

The mechanism works as follows. First, we query the value of each agent for her top-ranked item, and define $B:=\max_{i\in N}v_i(\topi(i))$ as the maximum value over all agents. We choose the first agent $i^\star$ in $\prec$ with top value equal to $B$, and assign $\topi(i^\star)$ to $i^\star$. Afterwards, for every $\ell \in \{1,\ldots,k-1\}$, in increasing order, we define the threshold $\tau_\ell=B r_k^{-\ell}$ and process each currently unmatched agent in order $\prec$.  When processing agent $i$, if not already known, we query the value of $i$ for her favorite item $a$ among those that are currently unmatched.  If $v_i(a)\ge\tau_\ell$, we match $i$ to $a$. After all thresholds have been considered, we match the remaining agents and items using their respective fixed orders.

\begin{mechanism}{Geometric Maximal Matching $\operatorname{GMM}(k)$}
\label{alg:gmm}
\item Query $v_i(\topi(i))$ for every agent $i$, and let $B:=\max_i v_i(\topi(i))$.  
\item Choose the first agent $i^\star$ in $\prec$ with $v_{i^\star}(\topi(i^\star))=B$, and initialize $M=\{(i^\star,\topi(i^\star))\}$.
\item For each $\ell \in \{1,\ldots,k-1\}$, in increasing order:
  \begin{enumerate}[label=(\alph*),leftmargin=2.2em,itemsep=1pt,topsep=2pt]
  \item[] Compute the threshold $\tau_\ell=B r_k^{-\ell}$.
  \item[] For each unmatched agent $i$ in order $\prec$:
  \begin{enumerate}[label=(\roman*),leftmargin=2.2em,itemsep=2pt,topsep=2pt]
      \item[] Let $a$ be $i$'s most-preferred currently unmatched item;
      \item[] Query $v_i(a)$ if it is not already known;
      \item[] If $v_i(a)\ge\tau_\ell$, add $(i,a)$ to $M$.
  \end{enumerate}
  \end{enumerate}
\item Complete $M$ by pairing the remaining agents and items in their respective fixed orders.
\end{mechanism}

Let $M_\ell$ be the partial matching after level $\ell$.

\begin{lemma}
\label{lem:maximality}
For each $\ell \in \{ 1,\ldots,k-1 \}$, if agent $i$ and item $a$ are both unmatched in $M_\ell$, then $v_i(a)<\tau_\ell$.
\end{lemma}

\begin{proof}
Assume that agent $i$ and item $a$ are left unmatched after level $\ell$. Since matches are permanent, $i$ was processed at that level with $a$ still available. Her favorite available item therefore had value at least $v_i(a)$. Hence $v_i(a)<\tau_\ell$, since otherwise the mechanism would have matched $i$ to her favorite available item at level $\ell$.
\end{proof}

Since completing $M_{k-1}$ to a perfect matching can only increase social welfare, it suffices to compare the welfare of $M_{k-1}$ with
that of an optimal matching. The following lemma bounds the value of each optimal edge according to which of its endpoints the mechanism matches and when.

\begin{lemma}
\label{lem:charging}
Let $M^\star$ be an optimal matching. Every edge $(i,a)\in M^\star$ satisfies exactly one of the following.
\begin{enumerate}[label=(\Alph*),itemsep=2pt,topsep=3pt]
\item Agent $i$ is matched in $M_{k-1}$ and item $a$ was available just before $i$ was matched. Then, $v_i(a)\le v_i(M_{k-1}(i))$.
\item Item $a$ is matched in $M_{k-1}$ to an agent $j\ne i$, and either $i$ is unmatched or $a$ was matched before $i$.
If $j=i^\star$, then $v_i(a)\le v_j(a)$. Otherwise, $v_i(a)\le r_k v_j(a)$.
\item Both $i$ and $a$ are unmatched in $M_{k-1}$. Then, $v_i(a)<\tau_{k-1}$.
\end{enumerate}
\end{lemma}

\begin{proof}
We consider each case separately. 

\medskip
\noindent 
{\bf Case (A).} Since $a$ was available just before $i$ was matched and the mechanism assigned $i$ her highest-ranked item among those still available, we have $v_i(a)\le v_i(M_{k-1}(i))$.

\medskip
\noindent 
{\bf Case (B).} If $j=i^\star$, then $v_i(a)\le v_i(\topi(i))\le B=v_j(a)$, since $B$ is the largest top value.
Otherwise, $(j,a)$ was added to the matching at some level $\ell$, and thus $v_j(a)\ge\tau_\ell$. 
\begin{itemize}
    \item If $\ell=1$, then $v_i(a)\le B=r_k\tau_1\le r_k v_j(a)$. 
    \item If $\ell\ge2$, item $a$ was still unmatched after level $\ell-1$. Since $i$ is left unmatched or got matched after $a$, $i$ was also still unmatched after level $\ell-1$. Hence, by \cref{lem:maximality}, $v_i(a)<\tau_{\ell-1}=r_k\tau_\ell\le r_k v_j(a)$.
\end{itemize}

\medskip
\noindent 
{\bf Case (C).} Both $i$ and $a$ are unmatched after level $k-1$. Hence, by \cref{lem:maximality}, $v_i(a)<\tau_{k-1}$.
\end{proof}

We can now bound the distortion of the mechanism. 

\begin{theorem}
\label{thm:lambda-upper}
For every integer $k\ge2$, Mechanism~\ref{alg:gmm} makes at most $k$ value queries per agent and its distortion is at most $1+r_k\le 2+(n-2)^{1/k}$.
\end{theorem}

\begin{proof}
Every agent is queried once initially for her top-ranked item. Afterwards, at each of the $k-1$ threshold levels, an unmatched agent is queried at most once for her currently favorite unmatched item. Consequently, the mechanism makes at most $k$ queries per agent.

Since all values are non-negative, completing $M_{k-1}$ into a perfect matching can only increase welfare. It therefore suffices to bound the optimal welfare in terms of the welfare of $M_{k-1}$. Let $M^\star$ be an optimal matching. Consider an arbitrary edge $(i,a)\in M^\star$. If $(i,a)$ falls under case (A) of \cref{lem:charging}, we charge $(i,a)$ to the edge of $M_{k-1}$ that contains $i$. Similarly, if $(i,a)$ falls under case (B) of \cref{lem:charging}, we charge it to the edge of $M_{k-1}$ that contains $a$. Since the agent and the item of an edge $e\in M_{k-1}$ each belong to exactly one edge of $M^\star$, $e$ is charged at most once in each of cases (A) and (B), hence at most twice overall.

We first bound the total value of the optimal edges charged to edges of $M_{k-1}$ other than the initial edge $(i^\star,\topi(i^\star))$. By \cref{lem:charging}, each such edge $e\in M_{k-1}$ is charged at most $v(e)$ in case (A) and at most $r_k v(e)$ in case (B). Thus, the total value charged to $e$ is at most $(1+r_k)v(e)$.  Since the initial edge has value $B$, the total value of the optimal edges charged to the other edges of $M_{k-1}$ is at most
\[
  \sum_{e\in M_{k-1}\setminus\{(i^\star,\topi(i^\star))\}}
    (1+r_k)v(e)
  = (1+r_k)\bigl(\SW_\bv(M_{k-1})-B\bigr).
\]

We next bound the charges to the initial edge $(i^\star,\topi(i^\star))$ together with the total value of the edges that fall under case (C) in \cref{lem:charging}. Since all items were available just before $i^\star$ was matched, the optimal edge of $i^\star$ falls under case (A) in \cref{lem:charging}. It is therefore charged to the initial edge and has value at most $B$. By \cref{lem:charging}, the value of each edge in case (C) is less than $\tau_{k-1}$.
\begin{itemize}
\item If $(i^\star,\topi(i^\star)) \in M^\star$, then at most $n-1$ edges of $M^\star$ can fall under case (C). Therefore, the total value is at most $B+(n-1)\tau_{k-1}$.

\item 
If $(j,\topi(i^\star)) \in M^\star$ for some agent $j \neq i^\star$, then $j$'s optimal edge falls under case (B); indeed, the mechanism assigns $\topi(i^\star)$ to $i^\star$ at the very first step, before $j$ is matched (if she ever gets matched).
The edge $(j,\topi(i^\star))$ is also charged to the initial edge $(i^\star,\topi(i^\star)) $ and its value is at most $B$. Since $j\neq i^\star$, the two charged edges are distinct
and neither falls under case (C), leaving at most $n-2$ edges for that case. Therefore, the total value is at most $2B+(n-2)\tau_{k-1}$.
\end{itemize}
Since $\tau_{k-1}\le B$, we have $B+(n-1)\tau_{k-1}\le 2B+(n-2)\tau_{k-1}$.
Thus, in any case, using \eqref{eq:rlambda}, we obtain the upper bound
\begin{align*}
  2B+(n-2)\tau_{k-1} =2B+(n-2)Br_k^{1-k} =(1+r_k)B.
\end{align*}

Every edge of $M^\star$ is either charged exactly once or falls under case (C). Adding the two bounds, we obtain
\begin{align*}
\OPT(\bv)
  \le (1+r_k)(\SW_\bv(M_{k-1})-B)+(1+r_k)B
  =(1+r_k)\SW_\bv(M_{k-1}).
\end{align*}
Finally, since $r_k\ge1$, by \eqref{eq:rlambda}, we have $(r_k-1)^k \le (r_k-1)r_k^{k-1}=n-2$. Taking $k$-th roots, we have $r_k-1 \leq (n-2)^{1/k}$, and thus the distortion is at most $1+r_k\le2+(n-2)^{1/k}$.
\end{proof}

\begin{corollary}
\label{cor:2eps}
For every fixed $\varepsilon \in (0,1]$, Mechanism~\ref{alg:gmm} achieves distortion at most $2+\varepsilon$ with $O(\log n)$ queries per agent.
\end{corollary}

\begin{proof}
For any $0<\varepsilon\le1$, let 
\begin{align*}
  k := 1+\left\lceil\log_{1+\varepsilon}\frac{n}{\varepsilon}\right\rceil.
\end{align*}
Then
\begin{align*}
    (1+\varepsilon)^k 
    = (1+\varepsilon)^{1+\left\lceil\log_{1+\varepsilon}\frac{n}{\varepsilon}\right\rceil} 
    \geq (1+\varepsilon)^{1+\log_{1+\varepsilon}\frac{n}{\varepsilon}}
    = \frac{(1+\varepsilon)n}{\varepsilon}
\end{align*}
and thus 
\begin{align*}
  n \le \varepsilon(1+\varepsilon)^{k-1}.
\end{align*}
Using this and \eqref{eq:rlambda}, we have
\begin{align*}
    (r_k-1)r_k^{k-1}=n-2 \le n \le \varepsilon(1+\varepsilon)^{k-1}  .
\end{align*}
Since the function $(r-1)r^{k-1}$ is strictly increasing on $[1,\infty)$, we have $r_k\le1+\varepsilon$. Thus,
by \cref{thm:lambda-upper}, the distortion is at most $1+r_k \le 2+\varepsilon$.
For any fixed $\varepsilon$, the number of queries required is $O(\log n)$.
\end{proof}

\subsection{Randomized Upper Bound}
\label{sec:rand-upper}

We now show how randomization improves the distortion achievable with a small number of queries. For every $k\ge1$, we design a randomized mechanism that makes at most $k$ value queries per agent and achieves distortion $O\!\left(\frac{\log n}{k\log(1+(\log n)/k)}\right)$. Similarly to the deterministic mechanism in \cref{sec:det-upper}, our mechanism builds a matching by comparing the revealed values to a sequence of thresholds.

For $k\ge2$, we proceed as in the deterministic mechanism by first querying every agent for her top-ranked item to identify the largest revealed value $B$ and make an initial assignment of value $B$. The main difference is that we now use a different sequence of thresholds for each of the remaining agents. In particular, we independently choose the first threshold of each agent by multiplying $B$ by a factor sampled uniformly on a logarithmic scale from $[n^{-1/(k-1)},1]$, and obtain each subsequent threshold by dividing the previous one by $n^{1/(k-1)}$. In each of the $k-1$ iterations, we process the unmatched agents in decreasing order of their thresholds, assigning to each agent her most-preferred unmatched item if the corresponding value meets the current threshold.

When $k=1$, we cannot query an agent both to determine $B$ and during a threshold iteration. To overcome this, we randomly partition the agents into two sets by independently placing each agent in either set with equal probability. We use the first set of agents to determine $B$ and make the initial assignment, and the second set of agents to run a single threshold iteration, choosing their thresholds independently by multiplying $B$ by factors sampled uniformly on a logarithmic scale from $[1/n,1]$. This way, we use just a single query per agent while ensuring that $B$ is the overall largest top value with probability at least $1/2$.

\begin{mechanism}{Randomized Geometric Maximal Matching
$\operatorname{RGMM}(k)$}
\label{alg:grid}
\item If $k=1$, let $S$ be a random set that contains each agent independently with probability $1/2$. \\
If $k\ge2$, let $S=N$.

\item If $S=\varnothing$, return the perfect matching defined by the fixed agent and item orders. Otherwise, query $v_i(\topi(i))$ for every agent $i\in S$, and let $B:=\max_{i\in S}v_i(\topi(i))$.

\item Choose the first agent $i^\star\in S$ in $\prec$ with
$v_{i^\star}(\topi(i^\star))=B$, and initialize
$M=\{(i^\star,\topi(i^\star))\}$.

\item If $k=1$, let $T=N\setminus S$. \\
If $k\ge2$, let $T=N\setminus\{i^\star\}$.

\item Let $L=\max\{1,k-1\}$. 

For each agent $i\in T$, independently draw $U_i$ uniformly from $[0,1)$.

For each $\ell\in\{1,\ldots,L\}$, in increasing order, process the unmatched agents in $T$ in increasing order of $U_i$, breaking ties according to $\prec$. 

For each such agent $i$:
\begin{enumerate}[label=(\alph*),leftmargin=2.2em,itemsep=1pt,topsep=2pt]
  \item Compute the threshold $\tau_{i,\ell}=B n^{-(\ell-1+U_i)/L}$.
  \item Let $a$ be $i$'s most-preferred currently unmatched item.
  \item Query $v_i(a)$ if it is not already known.
  \item If $v_i(a)\ge\tau_{i,\ell}$, add $(i,a)$ to $M$.
\end{enumerate}

\item Complete $M$ by pairing the remaining agents and items in their
respective fixed orders, and return it.
\end{mechanism}

Observe that every threshold of iteration $\ell$ lies in $(Bn^{-\ell/L},Bn^{-(\ell-1)/L}]$ and that, within an iteration, agents are processed in non-increasing order of their thresholds. Hence, over the whole execution, the mechanism processes the agents in non-increasing order of their current thresholds.

To bound the distortion of our mechanism, we define $\rho>1$ as the unique solution to
\begin{align}
  \rho\ln\rho &= \frac{\ln n}{L}.
  \label{eq:rand:rho}
\end{align}
The function $x\ln x$ is continuous and strictly increasing on $[1,\infty)$, equals zero at $x=1$, and tends to infinity as $x\to\infty$. Since the right-hand side of \eqref{eq:rand:rho} is positive, the equation has a unique solution $\rho>1$.

\begin{theorem}
\label{thm:rand-k}
For every integer $k\ge1$,
Mechanism~\ref{alg:grid} makes at most $k$ queries per agent
on every realization and achieves distortion at most $3\rho$ when $k\ge2$
and $10\rho$ when $k=1$. In both cases, its distortion is
\begin{align*}
  O\!\left(\frac{\log n}{k\log\left(1+\frac{\log n}{k}\right)}\right).
\end{align*}
\end{theorem}

Let $\bv$ be an arbitrary valuation profile with $\OPT(\bv)>0$, and let $j^\star$ be the first agent in $\prec$ with the largest top value over all agents. We condition our analysis on $j^\star\in S$, which occurs with probability $p=1$ if $k\ge2$ and $p=1/2$ if $k=1$. In this case, $i^\star=j^\star$, and $B$ is the maximum value over all agents and items, which is positive since $\OPT(\bv)>0$. Until the last step of the proof of \cref{thm:rand-k}, all probabilities and expectations are conditional on $j^\star\in S$.
Let $M_0$ be the initial partial matching, $M_\ell$ the partial matching after iteration $\ell$, and $M^\star$ an optimal matching for $\bv$. For each edge $e=(i,a)\in M^\star$, let $w(e)$ be the maximum value among the edges of $M_L$ incident to either $i$ or $a$, with $w(e)=0$ if both $i$ and $a$ are unmatched in $M_L$.

\begin{lemma}
\label{lem:rand-edge}
For every edge $e\in M^\star$ with $v(e)\ge \rho B/n$, $\E[w(e)] \ge \frac{p v(e)}{\rho}$.
\end{lemma}

\begin{proof}
Let $e=(i,a)$ be an edge of $M^\star$ with $v(e)\ge\rho B/n$. To simplify our notation, let $v:=v(e)$. Since $B$ is the largest top value, we have $v\le B$.

If $e$ shares an endpoint with the initial edge in $M_0$, then $w(e)\ge B\ge v$ on every realization. We may therefore assume that both $i$ and $a$ are unmatched in $M_0$. In particular, $i\ne j^\star$. Thus, conditional on $j^\star\in S$, we have $i\in T$ with the same probability $p$ (trivially if $k\ge2$ and by independence if $k=1$). Consider any choice of $S$ for which $j^\star\in S$ and $i\in T$. We show that the expected value of $w(e)$ conditional on this choice is at least $v/\rho$.

Consider a virtual execution of the mechanism that uses the thresholds of the real execution, with agent $i$ not participating in the threshold iterations. Let $t$ be the threshold at which $a$ is matched in the virtual execution, or zero if $a$ remains unmatched after the last iteration. Since both executions use the same $B$ and $M_0$, $t$ depends only on the thresholds of agents other than $i$
and is therefore independent of $U_i$. In addition, since the other agents are processed in the same relative order in both executions, the virtual and real partial matchings agree until $i$ is matched in the real execution. 

With the thresholds of all agents other than $i$ fixed, we can now consider two cases depending on how $t$ compares with $v/\rho$. In each case, we show that the expected value of $w(e)$ over the choice of $U_i$ is at least $v/\rho$.

\medskip

\noindent
\textbf{Case 1. $t\ge v/\rho$.}
If $i$ is matched in the real execution at a threshold of at least $t$, then she obtains a value of at least $t$. Otherwise, $i$ remains
unmatched while the mechanism processes thresholds of at least $t$. The virtual and real partial matchings therefore agree when $a$ is
matched at threshold $t$. The same agent receives $a$ in both executions, and her value for $a$ is at least $t$. In either case,
$w(e)\ge t\ge v/\rho$.

\medskip

\noindent
\textbf{Case 2. $t<v/\rho$.}
Since $\rho B/n\le v\le B$, the interval $(v/\rho,v]$ lies in $(B/n,B]$. A threshold lies in $(v/\rho,v]$ exactly when its
logarithm lies in $(\ln(v/\rho),\ln v]$, an interval of length $\ln v-\ln(v/\rho) = \ln \rho$. The logarithms of any two distinct thresholds of $i$ differ by at least $(\ln n)/L$, which by \eqref{eq:rand:rho} is equal to $\rho\ln\rho>\ln\rho$. Hence at most one of $i$'s thresholds lies in $(v/\rho,v]$.

Since $U_i$ is drawn uniformly from $[0,1)$, by the definition of $\tau_{i,\ell}$, we have that its logarithm
$\ln\tau_{i,\ell}$ is uniform on the interval
\begin{align*}
  J_\ell &=
  \left(\ln B-\frac{\ell\ln n}{L},\,
        \ln B-\frac{(\ell-1)\ln n}{L}\right].
\end{align*}
Each $J_\ell$ has length $(\ln n)/L$, and these intervals partition $(\ln(B/n),\ln B]$. Since $v/\rho\ge B/n$ and $v\le B$,
the non-empty intersections $J_\ell\cap(\ln(v/\rho),\ln v]$ form a partition of $(\ln(v/\rho),\ln v]$. The lengths of these intersections therefore add up to $\ln v-\ln(v/\rho)=\ln\rho$.
Since at most one of agent $i$'s thresholds can lie in $(v/\rho,v]$, the probability that this interval contains one of her thresholds is
\begin{align*}
  \Prb\bigl(\tau_{i,\ell}\in(v/\rho,v]\text{ for some }\ell\bigr)
  &=\sum_{\ell=1}^{L}\Prb\bigl(\tau_{i,\ell}\in(v/\rho,v]\bigr)\\
  &=\frac{L}{\ln n}\sum_{\ell=1}^{L}
      \bigl|J_\ell\cap(\ln(v/\rho),\ln v]\bigr|\\
  &=\frac{L\ln\rho}{\ln n}
   =\frac1\rho,
\end{align*}
where the last equality follows from \eqref{eq:rand:rho}.

In case agent $i$ has a threshold $\tau \in (v/\rho,v]$, $\tau$ must be her largest threshold that is at most $v$; any larger threshold at most $v$ would also lie in the interval, contradicting that it contains at most one of her thresholds. 
If $i$ was matched earlier, her threshold at that point was larger than $v$, and thus $v_i(M(i)) \geq v$. 
Otherwise, the virtual and real partial matchings agree just before the mechanism processes $i$ at $\tau$. 
Since $t<v/\rho$, item $a$ is still available in the virtual execution and thus also in the real execution, implying that $i$'s value for her highest-ranked available item is at least $v_i(a)=v$. Since $v \geq \tau$, the mechanism matches $i$ to that item, and therefore $v_i(M(i)) \geq v$. Hence, $w(e)\ge v$ whenever agent $i$ has a threshold in $(v/\rho,v]$.
This occurs with probability $1/\rho$, and thus $\Prb_{U_i}[w(e)\ge v]\ge 1/\rho$. Since $w(e)$ is non-negative on the remaining outcomes, $\E_{U_i}[w(e)]\ge v\,\Prb_{U_i}[w(e)\ge v]\ge v/\rho$.

Since the bound of $v/\rho$ holds for any choice of the other thresholds and any set $S$ for which $i\in T$, and since $i\in T$ with probability $p$ and $w(e)$ is always non-negative, we obtain $\E[w(e)]\ge pv/\rho$.
\end{proof}

We are now ready to prove \cref{thm:rand-k}.

\begin{proof}[Proof of \cref{thm:rand-k}]
If $k=1$, the sets $S$ and $T$ are disjoint and $L=1$; thus, each agent is queried at most once. If $k\ge2$, each agent is queried once initially and at most once in each of the $L=k-1$ threshold iterations, for a total of at most $k$ queries. We can now focus on bounding the distortion. Let $M$ be the matching returned by the mechanism when given as input an ordinal profile $\succ$ that is consistent with $\bv$.

For each optimal edge $e\in M^\star$ with $w(e)>0$, consider the edges of $M_L$ that share an endpoint with $e$ and choose the one of largest value. By definition, the value of the chosen edge is $w(e)$. Each edge of $M_L$ can be chosen at most twice, since each of its endpoints belongs to exactly one edge of $M^\star$. Hence,
\begin{align*}
  \sum_{e\in M^\star} w(e) \le 2\SW_\bv(M_L).
\end{align*}
By \cref{lem:rand-edge} and since $w(e) \geq 0$ for every $e \in M^\star$, we have 
\begin{align*}
  \E[\SW_\bv(M)]
  \ge \E[\SW_\bv(M_L)]
  \ge \frac12\sum_{e\in M^\star}\E[w(e)]
  \ge \frac{p}{2\rho}\sum_{\substack{e\in M^\star\\v(e)\ge\rho B/n}} v(e).
\end{align*}
Since $M^\star$ contains $n$ edges, those with $v(e)<\rho B/n$ contribute at most $\rho B$ in total, and therefore
\[\sum_{\substack{e\in M^\star\\v(e)\ge\rho B/n}} v(e) \geq \OPT(\bv)-\rho B.\]
Using this together with the fact that $\E[\SW_\bv(M)]\ge B$, we obtain
\begin{align*}
  \E[\SW_\bv(M)] \ge \frac{p}{2\rho}\bigl(\OPT(\bv)-\rho B\bigr) \geq \frac{p}{2\rho} \OPT(\bv)- \frac{p}{2} \E[\SW_\bv(M)].
\end{align*}
Rearranging, we have 
\begin{align*}
  \OPT(\bv) \le \frac{2+p}{p}\rho\,\E[\SW_\bv(M)].
\end{align*}
The unconditional expected welfare is at least $p$ times the conditional expected welfare, so the distortion is at most $\frac{2+p}{p^2}\rho$. If $k\geq 2$, since $p=1$, the distortion is at most $3\rho$. Similarly, if $k=1$, since $p=1/2$, the distortion is at most $10\rho$. For the asymptotic bound, since $\ln\rho\le\rho-1$ and $L\le k$, by \eqref{eq:rand:rho}, we have
\begin{align*}
  1+\frac{\ln n}{k} \le 1+\rho\ln\rho \le 1+\rho(\rho-1) \le \rho^2.
\end{align*}
Thus $\ln\rho\ge\frac12\ln(1+(\ln n)/k)$. By \eqref{eq:rand:rho}, and since
$L\ge k/2$, we have
\begin{align*}
  \rho
  =\frac{\ln n}{L\ln\rho}
  &\le \frac{4\ln n}{k\ln\!\left(1+\frac{\ln n}{k}\right)}.
\end{align*}
Therefore, the distortion is at most $\frac{2+p}{p^2}\rho = O\!\left(\frac{\log n}{k\log\left(1+\frac{\log n}{k}\right)}\right)$.
\end{proof}

Using $k=1$ and $k = \Theta(\log{n})$ in \cref{thm:rand-k}, we obtain the following corollary. 

\begin{corollary}
\label{cor:rand-one-pass}
Mechanism~\ref{alg:grid} achieves distortion $O(\log n/\log\log n)$ with at most one query per agent, and constant distortion
with $O(\log n)$ queries per agent.
\end{corollary}

The lower bound in \cref{sec:rand-lower} shows that logarithmically many queries per agent are necessary for constant distortion, even for randomized mechanisms.

%-----------------------------------

\subsection{Randomized Lower Bound}
\label{sec:rand-lower}

We prove a distortion lower bound for randomized mechanisms that make at most $k$ queries per agent on every realization, even when
the queries are adaptive. For every $k\ge1$, this bound asymptotically matches the distortion guarantee of \cref{thm:rand-k}. 

\begin{theorem}
\label{thm:rand-lower}
For every integer $k\ge1$, any randomized
$k$-query mechanism has distortion
\begin{align*}
  \Omega\!\left(\frac{\log n}{k\log\left(1+\frac{\log n}{k}\right)}\right).
\end{align*}
\end{theorem}

\begin{proof}
Let $\calM$ be a randomized $k$-query mechanism. If $(\ln n)/k\le3$, the concavity of $\ln(1+x)$ on $[0,3]$ implies that  $\ln(1+(\ln n)/k)\ge(\ln 4)(\ln n)/(3k)$, and the distortion bound follows from the fact that $\dist(\calM)\ge1$. Suppose therefore that $(\ln n)/k>3$. For simplicity, let $R := \lceil(\ln n)/k\rceil$ and observe that, since $3 < (\ln n)/k \leq n$, we have $4 \leq R \leq n$.

We partition the items into blocks of increasing size. Let $L:=\lfloor\log_R n\rfloor$. We start with $R^{j-1}$ items in each block $A_j$, for each $j \in [L]$. Note that there are enough items to include in the blocks since
\begin{align*}
  \sum_{j=1}^L R^{j-1} =\frac{R^L-1}{R-1}\le R^L\le n.
\end{align*}
Any remaining items are included in $A_L$. The resulting block sizes satisfy $|A_{j+1}|\ge R|A_j|$ for every $j \in [L-1]$. Every agent ranks the items of $A_1$ first, followed by those of $A_2$, and so on. Within each block, the items are ordered arbitrarily but consistently over all agents. Let $\succ$ denote the resulting ordinal profile.

For each agent $i\in N$, we independently choose a \emph{special item} $a_i$ uniformly from the set $A$ of all items. The block containing $a_i$ is the \emph{special block} of $i$. The low and high values for items in block $A_j$ are
\begin{align*}
  \ell_j&=\frac{1}{R|A_j|}
  \text{ \ \ and \ \ }
  h_j=\frac{1}{2|A_j|}.
\end{align*}
For each $a\in A_j$, the value of agent $i$ for $a$ is 
\begin{align*}
    v_i(a) = 
    \begin{cases}
        h_j &\text{ if } a_i \in A_j; \\
        \ell_j &\text{ otherwise}.
    \end{cases}
\end{align*}
For every $j\in[L-1]$, agent $i$ has value at least $\ell_j$ for any item in $A_j$ and at most $h_{j+1}$ for any item in $A_{j+1}$.
Since $|A_{j+1}|\ge R|A_j|$, we have $h_{j+1}\le\ell_j/2<\ell_j$. In addition, all items within a block are tied in value. So, every valuation profile $\bv$ defined randomly this way is consistent with $\succ$.

Let $M$ be the matching computed by the mechanism. A query about an item in $A_j$ reveals only whether $A_j$ is the agent's special block, since the answer is $h_j$ in that case and $\ell_j$ otherwise. If agent $i$ is matched to an item in $A_j$, her contribution to the welfare of $M$ is $\ell_j$ plus an additional $h_j-\ell_j$ if $A_j$ is $i$'s special block. Since every item is used exactly once, the total contribution of the low values is $\sum_{j=1}^L |A_j|\ell_j=L/R$. To bound the total additional expected contribution of the high values, we need to count, for each agent $i$, the blocks $A_j$ for which the mechanism assigns $i$ an item from
$A_j$ when $A_j$ is her special block.

Fix the valuations of all agents other than $i$, as well as the internal randomness of the mechanism. Each query to $i$ reveals whether the queried block is her special block. Until the mechanism finds that block, every answer from $i$ is low, so the entire execution, including the queries to the other agents and the order in which blocks of $i$ are queried, is the same regardless of which block is special. Since the mechanism makes at most $k$ queries to $i$, at most $k$ blocks can be revealed as special. If the mechanism never queries $i$'s special block, all her answers are low and the mechanism assigns her the same item regardless of which unqueried block is special. She has a high value for that item only when the block containing it is her special block. This accounts for at most one further block. Hence there are at most $k+1$ blocks $A_j$ for which the mechanism assigns $i$ an item from $A_j$ when $A_j$ is her special block.

Since $a_i$ is drawn uniformly from $A$, the probability that $A_j$ is $i$'s special block is $|A_j|/n$. Agent $i$ receives an additional value of $h_j-\ell_j$ from $A_j$ only if $A_j$ is her special block and the mechanism assigns her an item from it. By the counting argument above, at most $k+1$ blocks can contribute in this way. Each of these blocks contributes 
\[\frac{|A_j|}{n}(h_j-\ell_j) = \frac{R-2}{2Rn}\] 
to the expectation over the draw of $a_i$. So, the expected additional value of $i$ is
\begin{align*}
  (k+1)\frac{R-2}{2Rn} &\le \frac{k+1}{2n}.
\end{align*}
This bound holds for every realization of the valuations of the other agents and the randomness of the mechanism. 
Summing over all $n$ agents and adding the contribution $L/R$ from the low values, we have
\begin{align*}
  \E[\SW_\bv(M)] &\le \frac{L}{R}+\frac{k+1}{2}.
\end{align*}

To lower-bound the optimal welfare, we can assign each item $a$ to one agent $i$ with $a_i=a$, if such an agent exists. Since each
agent draws exactly one special item, these assignments form a partial matching, which can be completed arbitrarily.
Since each item $a$ is drawn with probability $1/n$, the probability that no agent chooses $a$ as her special item is $(1-1/n)^n$. Using $1-x\le e^{-x}$ with $x=1/n$, we have $(1-1/n)^n\le(e^{-1/n})^n=e^{-1}$. Therefore,
\begin{align*}
  \Prb(a_i=a\text{ for some }i\in N)
  &=1-\left(1-\frac{1}{n}\right)^n
   \ge 1-e^{-1}
   \ge \frac12.
\end{align*}
If item $a\in A_j$ is chosen as the special item of at least one agent, that agent has value $h_j$ for it. 
Hence, by linearity of expectation, we have
\begin{align*}
  \E[\OPT(\bv)]
  &\ge \sum_{j=1}^L\sum_{a\in A_j}
      h_j\,\Prb\bigl(a_i=a \text{ for at least one } i\in N\bigr)\\
  &\ge \frac12\sum_{j=1}^L |A_j|h_j
   = \frac{L}{4}.
\end{align*}

Let $d$ be the maximum, over all realizations $\bv$ of the random valuation profile in our construction, of  $\OPT(\bv)/\E[\SW_\bv(\calM(\bv,\succ))]$, where the expectation is over the internal randomness of the mechanism. That is, $\OPT(\bv)\le d\cdot\E[\SW_\bv(\calM(\bv,\succ))]$, for every realization.
By averaging over all profiles and using the two welfare bounds, the distortion of the mechanism is
\begin{align*}
  \dist(\calM)
  &\ge d
   \ge \frac{\E[\OPT(\bv)]}{\E[\SW_\bv(M)]}
   \ge \frac{L}{4L/R+2(k+1)}.
\end{align*}
By the definition of $R = \left\lceil \frac{\ln n}{k}\right\rceil$, we have
\begin{align*}
  \frac{\ln n}{k} &\le R \le 1+\frac{\ln n}{k}.
\end{align*}
Changing base in the definition $L=\lfloor\log_R n\rfloor$ and using the upper bound on $R$, we obtain
\begin{align*}
  L \ge \frac12\log_R n
   = \frac{\ln n}{2\ln R}
   \ge \frac{\ln n}{2\ln\!\left(1+\frac{\ln n}{k}\right)}.
\end{align*}
Since the distortion bound established above is non-decreasing in both $L$ and $R$, by substituting their lower bounds, and using the fact that $\ln(1+(\ln n)/k)>\ln 4>1$ in the last step, we have
\begin{align*}
  \dist(\calM)
  &\ge \frac{L}{4L/R+2(k+1)}
  \ge \frac{ \frac{\ln n}{2\ln(1+(\ln n)/k)} }{ \frac{2k}{\ln(1+(\ln n)/k)}+2(k+1)}
  = \frac{\ln n}{4k+4(k+1)\ln\!\left(1+\frac{\ln n}{k}\right)}\\
  &\ge \frac{\ln n}{8(k+1)\ln\!\left(1+\frac{\ln n}{k}\right)}.
\end{align*}
Consequently, the distortion is $\Omega\!\left(\frac{\log n}{k\log(1+(\log n)/k)}\right)$ and the proof is complete.
\end{proof}

By \cref{thm:rand-k,thm:rand-lower}, for every $k \geq 1$, the optimal distortion among randomized $k$-query mechanisms is
\begin{align*}
  \Theta\!\left(\frac{\log n}{k\log\left(1+\frac{\log n}{k}\right)}\right).
\end{align*}
For any constant $k\ge1$, the optimal distortion is $\Theta(\log n/\log\log n)$. Since $x/\log(1+x)\to\infty$ as $x\to\infty$, constant distortion requires $(\log n)/k=O(1)$, or equivalently $k=\Omega(\log n)$. This lower bound also applies to deterministic mechanisms. Together with \cref{cor:2eps}, it establishes that $\Theta(\log n)$ queries per agent are necessary and sufficient to achieve constant distortion, with or without randomization.

\begin{remark}[Unit-sum valuations]
A common normalization assumption in the utilitarian distortion literature is that of \emph{unit-sum} valuations, according to which $\sum_{a\in A}v_i(a)=1$ for every agent $i\in N$. The lower bound in \cref{thm:rand-lower} holds even under this more restrictive class of valuation functions. In our construction, each agent has total value $1/2$ for the items in her special block and $1/R$ for the items in each of the other $L-1$ blocks. By dividing all values by $Z=1/2+(L-1)/R$, we obtain unit-sum valuations consistent with $\succ$. The two possible answers to a query in $A_j$ become $h_j/Z$ and $\ell_j/Z$. The same argument bounds the number of choices of special block for which an agent can receive an item in that block. Both welfare bounds are multiplied by $1/Z$, which cancels in the distortion bound.
\end{remark}

\section{Single-Winner Voting}\label{sec:sw-voting}
Having established the query complexity of constant distortion in one-sided matching, we now turn to single-winner voting, where $n$ agents have preferences over $m$ alternatives and the goal is to choose a single alternative. In contrast to one-sided matching, the number of alternatives need not be equal to the number of agents. Given a valuation profile $\bv$, the social welfare of an alternative $a\in A$ is
\begin{align*}
\SW_\bv(a)=\sum_{i\in N}v_i(a).
\end{align*}
Hence, $\OPT(\bv)=\max_{a\in A}\SW_\bv(a)$.

We design a deterministic mechanism that achieves constant distortion using $O(\log m)$ queries per agent, asymptotically matching the lower bound of $\Omega(\log m)$ queries~\citep{CF26}. In fact, our mechanism achieves distortion arbitrarily close to $1$ with the same asymptotic number of queries.

\subsection{The Mechanism}
As in our matching mechanisms, our voting mechanism uses geometric thresholds. In matching, it suffices to consider the favorite available item of each unmatched agent at each threshold. In voting, however, every alternative remains a possible outcome throughout the execution of the mechanism. Rather than identifying exactly which alternatives meet each threshold, it maintains two prefixes of the ranking of each agent: one consisting of alternatives that are guaranteed to meet the threshold and one consisting of alternatives that may meet the threshold. This allows us to control the uncertainty about the social welfare of each alternative without having to accurately estimate all individual valuations.

For a rational parameter $\delta\in(0,1/4]$, we will show that the mechanism achieves distortion at most $1+4\delta$ and, for $\delta\ge 1/m$, it makes at most
\[
\frac{10\lceil\log_2 m\rceil}{\delta}\left\lceil\log_2\frac1\delta\right\rceil
\]
queries per agent. The agents are processed in order $\prec$.

\medskip\noindent\textbf{Geometric thresholds.}
Let $L=\lceil\log_{1+\delta}(m/\delta)\rceil$ and, for each agent $i$, define the thresholds
\begin{align*}
\tau_{i,\ell} =
\begin{cases}
\frac{v_i(\topi(i))}{(1+\delta)^\ell}, & \ell\in\{0,\ldots,L\}; \\
0, & \ell=L+1.
\end{cases}
\end{align*}
For every $\ell\in\{0,\ldots,L\}$, let $\Delta_{i,\ell}=\tau_{i,\ell}-\tau_{i,\ell+1}$ be the difference between two consecutive thresholds. When processing agent $i$, we first query the value $v_i(\topi(i))$ she has for her top-ranked alternative. If $v_i(\topi(i))=0$, we simply proceed to the next agent; otherwise, we compute the thresholds and their differences. We use these differences rather than the thresholds themselves to gradually construct an estimate of $v_i(a)$ for every alternative $a$ as we process the thresholds. In particular, whenever we establish that $v_i(a)\ge\tau_{i,\ell}$, we add $\Delta_{i,\ell}$ to the estimate of $v_i(a)$ without overestimating its actual value. If we were to determine exactly which thresholds are met by each alternative, the resulting estimate would be equal to the largest threshold that is at most $v_i(a)$ (or zero if no positive threshold is met).

However, to limit the number of queries, rather than determining exactly which alternatives meet each threshold $\tau_{i,\ell}$, we identify two prefixes $C$ and $P$ of the ranking of agent $i$ such that
\begin{equation}\label{eq:sw-prefix}
C\subseteq\{a:v_i(a)\ge\tau_{i,\ell}\}\subseteq P.
\end{equation}
We refer to $C$ as the \emph{certified prefix} and to $P$ as the \emph{possible prefix}. The alternatives in $C$ are guaranteed to meet the threshold, while those outside $P$ are guaranteed not to meet it.
For the alternatives in $P\setminus C$, we do not know whether they meet the threshold.

\medskip
\noindent
\textbf{Scores.}
For every alternative $a$, we maintain two scores, $F(a)$ and $D(a)$, both initialized to zero. Once we have identified the prefixes $C$ and $P$ for threshold $\tau_{i,\ell}$, we update these scores as follows:
\[
\begin{array}{c|cc}
 & \text{Change in }F(a) & \text{Change in }D(a) \\ \hline
 a\in C & \Delta_{i,\ell} & -\delta\Delta_{i,\ell} \\
 a\in P\setminus C & 0 & (1+\delta)\Delta_{i,\ell} \\
 a\notin P & 0 & 0
\end{array}
\]
After processing all agents, we return an alternative with maximum score $F(a)$.

Intuitively, $F(a)$ captures the part of the social welfare of $a$ that we have established through our queries, whereas $D(a)$ captures the uncertainty in our estimate, taking into account the approximation error we can tolerate. To ensure that the alternative returned by the mechanism has sufficiently high social welfare, we need to keep $D(a)$ small for every alternative $a$ while limiting the number of queries.

\medskip\noindent\textbf{Weights.}
To determine how much uncertainty we can afford at each threshold, we assign weights to the alternatives based on their scores $D(a)$. For every agent $i$ with $v_i(\topi(i))>0$, we set
\[
\lambda_i=\frac{\lceil\log_2 m\rceil}{\delta\max\{v_i(\topi(i)),\max_{a\in A}F(a)\}},
\]
where $F(a)$ is the score of $a$ when the mechanism starts processing agent $i$. This parameter is used to scale the scores $D(a)$ relative to the maximum score established so far and the top value of agent $i$, allowing us to control both the distortion and the number of queries. Before processing each threshold, we assign to each alternative $a$ a weight based on its current score $D(a)$ as follows:
\begin{equation}\label{eq:sw-weights}
p(a)=2^{\lfloor\lambda_i D(a)\rfloor}.
\end{equation}
For any set of alternatives $S\subseteq A$, let $p(S)=\sum_{a\in S}p(a)$.

Since alternatives with larger scores $D(a)$ have (weakly) larger weights, we give priority to resolving the uncertainty about these alternatives. In particular, for each threshold $\tau_{i,\ell}$, we determine the prefixes $C$ and $P$ so that
\begin{equation}\label{eq:sw-tol}
p(P\setminus C)\le\frac{\delta}{4}\,2^{-\lceil2\lambda_i\Delta_{i,\ell}\rceil}p(C).
\end{equation}
As we show in the analysis, this condition ensures that the potential $\sum_{a\in A}2^{\lambda_i D(a)}$ does not increase when we update the scores, allowing us to control the scores $D(a)$ and, consequently, bound the distortion of the mechanism. We round down the exponents in \eqref{eq:sw-weights} and \eqref{eq:sw-tol} so that the mechanism can be implemented using rational arithmetic whenever the query responses and $\delta$ are rational.

\medskip
\noindent
\textbf{Weighted prefix search.}
Since the top-ranked alternative of each agent $i$ meets all thresholds, we initialize $C=\{\topi(i)\}$. For each threshold $\tau_{i,\ell}$, we then identify prefixes $C$ and $P$ that satisfy \eqref{eq:sw-tol} in two steps:
\begin{itemize}
    \item \textbf{Expansion.}
    We traverse the ranking of $i$ from the top until the total weight of the alternatives considered is at least $4p(C)$, and query the value of the last such alternative $b$. If $v_i(b)\ge\tau_{i,\ell}$, we extend $C$ to include $b$ and all alternatives ranked above it, and then repeat. If $v_i(b)<\tau_{i,\ell}$, we set $P$ to the prefix consisting of all alternatives ranked strictly above $b$. 
    If no prefix of weight at least $4p(C)$ exists, we set $P=A$. In the latter two cases, we have $p(P)<4p(C)$ and proceed to the next step.

    \item \textbf{Refinement.} We perform a weighted binary search on $P\setminus C$. In particular, we query the value of an alternative $b\in P\setminus C$ such that the total weight of the alternatives in $P\setminus C$ ranked above $b$ and that of those ranked below $b$ are both at most $p(P\setminus C)/2$. If $v_i(b)\ge\tau_{i,\ell}$, we extend $C$ to include $b$ and all alternatives ranked above it. Otherwise, we restrict $P$ to consist of all alternatives ranked strictly above $b$. We repeat this process until \eqref{eq:sw-tol} is satisfied.
\end{itemize}
Since the thresholds are decreasing, we retain the certified prefix $C$ when moving from one threshold to the next. The weights, however, are recomputed after updating the scores at each threshold.

\medskip
\noindent
\textbf{The complete mechanism.}
We summarize the steps of the mechanism in the following pseudocode.

\begin{mechanism}{Weighted Prefix Search $\operatorname{WPS}(\delta)$}
\label{alg:sw-wps}
\item Initialize $F(a)=D(a)=0$ for every alternative $a\in A$.
\item Consider the agents according to $\prec$. For each agent $i$, query $v_i(\topi(i))$. If $v_i(\topi(i))=0$, move on to the next agent. Otherwise, compute the thresholds and the parameter $\lambda_i$, and set $C=\{\topi(i)\}$.
For each $\ell\in\{0,\ldots,L\}$ in increasing order:
  \begin{enumerate}[label=(\alph*),leftmargin=2.2em,itemsep=2pt,topsep=2pt]
    \item For each alternative $a\in A$, compute its weight $p(a)$ according to \eqref{eq:sw-weights}.
    \item While there exists a prefix of weight at least $4p(C)$, let $b$ be the last alternative of the shortest such prefix and query $v_i(b)$ (if not already known). If $v_i(b)\ge\tau_{i,\ell}$, extend $C$ to include $b$ and all alternatives ranked above it. Otherwise, set $P$ to consist of all alternatives ranked strictly above $b$ and proceed to step (c). If no prefix of weight at least $4p(C)$ exists, set $P=A$.
    \item While \eqref{eq:sw-tol} is not satisfied, query the value of a weighted median alternative $b\in P\setminus C$ (if not already known). If $v_i(b)\ge\tau_{i,\ell}$, extend $C$ to include $b$ and all alternatives ranked above it. Otherwise, restrict $P$ to consist of all alternatives ranked strictly above $b$.
    \item For every alternative $a\in C$, increase $F(a)$ by $\Delta_{i,\ell}$ and decrease $D(a)$ by $\delta\Delta_{i,\ell}$. For every alternative $a\in P\setminus C$, increase $D(a)$ by $(1+\delta)\Delta_{i,\ell}$.
  \end{enumerate}
\item Return an alternative $w\in\arg\max_{a\in A}F(a)$.
\end{mechanism}

\subsection{Distortion}
We next establish the distortion of $\operatorname{WPS}(\delta)$. The proof consists of bounding the social welfare of each alternative in terms of its scores and then showing that the uncertainty captured by the scores $D(a)$ is sufficiently small.

\begin{theorem}\label{thm:sw-dist}
For every rational $\delta\in(0,1/4]$, the distortion of Mechanism~\ref{alg:sw-wps} is at most $1+4\delta$.
\end{theorem}

Since the mechanism returns an alternative with maximum score $F(a)$, we first need to establish how well the scores approximate the social welfare of the alternatives. In particular, we show that $F(a)$ is a lower bound on the social welfare of $a$, while an upper bound can be obtained using both $F(a)$ and $D(a)$ and the maximum score.

\begin{lemma}\label{lem:sw-scores}
At the end of Mechanism~\ref{alg:sw-wps}, for every alternative $a\in A$,
\begin{align*}
F(a)\le\SW_\bv(a)\le (1+2\delta)F(a)+D(a) +\delta\max_{b\in A}F(b).
\end{align*}
\end{lemma}

\begin{proof}
Fix an alternative $a\in A$. We first show that, for every agent $i$,
\begin{equation}\label{eq:sw-rounded}
\frac{v_i(a)-\frac{\delta}{m}v_i(\topi(i))}{1+\delta}
\le \sum_{\ell:\,v_i(a)\ge\tau_{i,\ell}}\Delta_{i,\ell}
\le v_i(a) \,.
\end{equation}
If $v_i(a)<\tau_{i,L}$, then
\begin{align*}
\sum_{\ell:\,v_i(a)\ge\tau_{i,\ell}}\Delta_{i,\ell}=0\le v_i(a).
\end{align*}
Furthermore, since $L=\lceil\log_{1+\delta}(m/\delta)\rceil$, we have
\begin{align*}
\tau_{i,L}
=\frac{v_i(\topi(i))}{(1+\delta)^L}
\le\frac{v_i(\topi(i))}{(1+\delta)^{\log_{1+\delta}(m/\delta)}}
=\frac{\delta}{m}v_i(\topi(i)),
\end{align*}
which, together with $v_i(a)<\tau_{i,L}$, implies that
\begin{align*}
\frac{v_i(a)-\frac{\delta}{m}v_i(\topi(i))}{1+\delta}
\le 0
=\sum_{\ell:\,v_i(a)\ge\tau_{i,\ell}}\Delta_{i,\ell}.
\end{align*}
Otherwise, let $j\in\{0,\ldots,L\}$ be the smallest index such that $\tau_{i,j}\le v_i(a)$. For the upper bound, we have
\begin{align*}
\sum_{\ell:\,v_i(a)\ge\tau_{i,\ell}}\Delta_{i,\ell}
&=\sum_{\ell=j}^L(\tau_{i,\ell}-\tau_{i,\ell+1})
=\tau_{i,j}
\le v_i(a).
\end{align*}
For the lower bound, observe that $v_i(a)=\tau_{i,0}$ if $j=0$, whereas $v_i(a)<\tau_{i,j-1}=(1+\delta)\tau_{i,j}$ if $j \geq 1$. 
Hence, in either case,
\begin{align*}
\sum_{\ell:\,v_i(a)\ge\tau_{i,\ell}}\Delta_{i,\ell}
&=\tau_{i,j}
\ge\frac{v_i(a)}{1+\delta}
\ge\frac{v_i(a)-\frac{\delta}{m}v_i(\topi(i))}{1+\delta}. 
\end{align*}

When processing threshold $\tau_{i,\ell}$ of an agent $i$ with $v_i(\topi(i))>0$, the mechanism increases $F(a)$ by $\Delta_{i,\ell}$ if and only if $a\in C$. Since $C\subseteq\{a:v_i(a)\ge\tau_{i,\ell}\}$ by \eqref{eq:sw-prefix}, the score $F(a)$ increases only if $v_i(a)\ge\tau_{i,\ell}$. For an agent $i$ with $v_i(\topi(i))=0$, the mechanism does not update the scores and we have $\Delta_{i,\ell}=0$ for every $\ell\in\{0,\ldots,L\}$. Hence, by summing over all agents and thresholds, and using the upper bound in \eqref{eq:sw-rounded}, we obtain
\begin{align*}
F(a)
\le \sum_{i\in N}\sum_{\ell:\,v_i(a)\ge\tau_{i,\ell}}\Delta_{i,\ell} 
\le \sum_{i\in N}v_i(a)
=\SW_\bv(a).
\end{align*}
Similarly, for each threshold $\tau_{i,\ell}$ of an agent $i$ with $v_i(\topi(i))>0$, the quantity $(1+2\delta)F(a)+D(a)$ increases by $(1+\delta)\Delta_{i,\ell}$ if and only if $a\in P$. By \eqref{eq:sw-prefix}, every alternative $a$ with $v_i(a)\ge\tau_{i,\ell}$ belongs to $P$. Hence, the quantity $(1+2\delta)F(a)+D(a)$ increases by $(1+\delta)\Delta_{i,\ell}$ whenever $v_i(a)\ge\tau_{i,\ell}$, and possibly even when $v_i(a)<\tau_{i,\ell}$. By summing over all agents and thresholds, and using the lower bound in \eqref{eq:sw-rounded}, we have
\begin{align*}
(1+2\delta)F(a)+D(a)
&\ge (1+\delta)\sum_{i \in N} \sum_{\ell:\,v_i(a)\ge\tau_{i,\ell}}\Delta_{i,\ell}\\
&\ge \sum_{i\in N} \left(v_i(a)-\frac{\delta}{m}v_i(\topi(i))\right)\\
&=\SW_\bv(a)-\frac{\delta}{m}\sum_{i\in N}v_i(\topi(i)).
\end{align*}
By combining the two bounds, we obtain
\begin{equation}\label{eq:sw-sw}
F(a)\le\SW_\bv(a)\le (1+2\delta)F(a)+D(a) +\frac{\delta}{m}\sum_{i\in N}v_i(\topi(i)).
\end{equation}

Since the top-ranked alternative of each agent $i$ with positive top value belongs to $C$ throughout the processing of the agent, its score increases by
\begin{align*}
\sum_{\ell=0}^L\Delta_{i,\ell}
=\tau_{i,0}
=v_i(\topi(i)).
\end{align*}
Hence,
\begin{align*}
\sum_{i\in N}v_i(\topi(i))
\le\sum_{a\in A}F(a)
\le m\max_{a\in A}F(a).
\end{align*}
By substituting this bound into \eqref{eq:sw-sw}, we obtain
\begin{align*}
F(a)\le\SW_\bv(a)
\le (1+2\delta)F(a)+D(a)+\delta\max_{b\in A}F(b),
\end{align*}
as desired.
\end{proof}

By \Cref{lem:sw-scores} and since the mechanism returns an alternative with maximum score $F(a)$, to show that its distortion is at most $1+4\delta$, it suffices to establish that
\begin{equation}\label{eq:sw-goal}
D(a)\le\delta\max_{b\in A}F(b)
\end{equation}
for every alternative $a\in A$ at the end of the mechanism.

To establish this bound, for each agent $i$ with $v_i(\topi(i))>0$ and each set of alternatives $S\subseteq A$, we define the potential function
\begin{align*}
\Phi_i(S)=\sum_{a\in S}2^{\lambda_i D(a)}.
\end{align*}
If $\Phi_i(A)\le m$, then $D(a)\le\log_2(m)/\lambda_i$ for every alternative $a\in A$. By the definition of $\lambda_i$, this gives us a bound on $D(a)$ in terms of the top value of agent $i$ and the maximum score at the start of processing this agent. To show that $\Phi_i(A)\le m$ throughout the mechanism, we first establish that the condition imposed on the prefixes in \eqref{eq:sw-tol} ensures that the potential does not increase when the scores are updated after processing a threshold.

\begin{lemma}\label{lem:sw-threshold}
For every agent $i$ with $v_i(\topi(i))>0$, the potential $\Phi_i(A)$ does not increase when the scores are updated after processing any threshold $\tau_{i,\ell}$.
\end{lemma}

\begin{proof}
Fix a threshold $\tau_{i,\ell}$ and consider the potential $\Phi_i(S)$ for every set $S\subseteq A$ before updating the scores. Since $D(a)$ increases by $(1+\delta)\Delta_{i,\ell}$ for every $a\in P\setminus C$, decreases by $\delta\Delta_{i,\ell}$ for every $a\in C$, and remains unchanged for every $a\notin P$, the change in $\Phi_i(A)$ is equal to
\begin{equation}\label{eq:sw-change}
\begin{aligned}
&\Phi_i(P\setminus C)\left(2^{(1+\delta)\lambda_i\Delta_{i,\ell}}-1\right) -\Phi_i(C)\left(1-2^{-\delta\lambda_i\Delta_{i,\ell}}\right).
\end{aligned}
\end{equation}
By the definition of the weights in \eqref{eq:sw-weights}, we have $p(S)\le\Phi_i(S)\le 2p(S)$ for every set $S\subseteq A$. Hence, by \eqref{eq:sw-tol}, we obtain
\begin{align*}
\Phi_i(P\setminus C)
&\le 2p(P\setminus C)
\le\frac{\delta}{2}2^{-\lceil2\lambda_i\Delta_{i,\ell}\rceil}p(C)
\le\frac{\delta}{2}2^{-2\lambda_i\Delta_{i,\ell}}\Phi_i(C).
\end{align*}
For every $x\ge 0$, by integrating the increasing function $2^t\ln 2$ over $[0,x]$, we have $x\ln 2\le 2^x-1\le x2^x\ln 2$. 
By applying the upper bound to $(1+\delta)x$, we obtain
\begin{align*}
\frac{\delta}{2}2^{-2x}\left(2^{(1+\delta)x}-1\right)
&\le \frac{\delta}{2}2^{-2x} \cdot (1+\delta)x 2^{(1+\delta)x} \ln{2} \\
&=\frac{\delta(1+\delta)}{2}x 2^{-(1-\delta)x} \ln{2}\\
&\le\delta x 2^{-\delta x} \ln{2},
\end{align*}
where the last inequality follows since $\delta\le 1/4$, and thus $(1+\delta)/2\le 1$ and $1-\delta\ge\delta$. By applying the lower bound to $\delta x$, we further obtain
\begin{align*}
\delta x  2^{-\delta x} \ln{2}
\le 2^{-\delta x}\left(2^{\delta x}-1\right)
=1-2^{-\delta x}.
\end{align*}
Combining the two inequalities, we conclude that
\begin{align*}
\frac{\delta}{2}2^{-2x}\left(2^{(1+\delta)x}-1\right)
\le 1-2^{-\delta x}.
\end{align*}
Now, by setting $x=\lambda_i\Delta_{i,\ell}$, we obtain
\begin{align*}
\Phi_i(P\setminus C)\left(2^{(1+\delta)\lambda_i\Delta_{i,\ell}}-1\right)
&\le\frac{\delta}{2}2^{-2\lambda_i\Delta_{i,\ell}}
\left(2^{(1+\delta)\lambda_i\Delta_{i,\ell}}-1\right)\Phi_i(C)\\
&\le\Phi_i(C)\left(1-2^{-\delta\lambda_i\Delta_{i,\ell}}\right).
\end{align*}
By \eqref{eq:sw-change}, the change in $\Phi_i(A)$ is thus non-positive, as desired.
\end{proof}

Although \Cref{lem:sw-threshold} ensures that the potential does not increase while processing an agent, the potential function itself changes when we move to the next agent, as its definition depends on $\lambda_i$. Since the potential is initially equal to $m$, to establish that it is at most $m$ throughout the mechanism, it remains to show that this bound is preserved when moving from one agent to the next.

\begin{lemma}\label{lem:sw-potential}
For every agent $i$ with $v_i(\topi(i))>0$, we have $\Phi_i(A)\le m$ throughout the execution of Mechanism~\ref{alg:sw-wps} for agent $i$.
\end{lemma}

\begin{proof}
We prove the claim by induction over the agents with positive top value according to $\prec$. When we start processing the first such agent $i$, we have $D(a)=0$ for every alternative $a\in A$, and thus $\Phi_i(A)=m$. By \Cref{lem:sw-threshold}, the potential $\Phi_i(A)$ does not increase when processing any threshold of agent $i$. Hence, $\Phi_i(A)\le m$ throughout the processing of agent $i$.

Now, suppose that $\Phi_i(A)\le m$ throughout the processing of agent $i$, and let $j$ be the next agent with positive top value according to $\prec$. Let $F_i(a)$ and $F_j(a)$ be the scores of alternative $a$ at the start of processing agents $i$ and $j$, respectively. Since the scores $F(a)$ never decrease and $F(\topi(i))$ increases by $v_i(\topi(i))$ when processing agent $i$, we have
\begin{align*}
\max_{a\in A}F_j(a)
\ge\max\left\{v_i(\topi(i)),\max_{a\in A}F_i(a)\right\}.
\end{align*}
Hence,
\begin{align*}
\lambda_j
&=\frac{\lceil\log_2 m\rceil}
{\delta\max\{v_j(\topi(j)),\max_{a\in A}F_j(a)\}}\\
&\le\frac{\lceil\log_2 m\rceil}
{\delta\max_{a\in A}F_j(a)}\\
&\le\frac{\lceil\log_2 m\rceil}
{\delta\max\{v_i(\topi(i)),\max_{a\in A}F_i(a)\}}\\
&=\lambda_i.
\end{align*}
Since $\lambda_j/\lambda_i\in(0,1]$, the function $x^{\lambda_j/\lambda_i}$ is concave. Furthermore, the scores $D(a)$ remain unchanged between the end of processing agent $i$ and the start of processing agent $j$. Thus, by Jensen's inequality, at the start of processing agent $j$ we have
\begin{align*}
\frac{\Phi_j(A)}{m}
&=\frac{1}{m}\sum_{a\in A}
\left(2^{\lambda_iD(a)}\right)^{\lambda_j/\lambda_i}\\
&\le\left(\frac{1}{m}\sum_{a\in A}
2^{\lambda_iD(a)}\right)^{\lambda_j/\lambda_i}\\
&=\left(\frac{\Phi_i(A)}{m}\right)^{\lambda_j/\lambda_i}\\
&\le 1,
\end{align*}
where the last inequality follows from the induction hypothesis. Hence, $\Phi_j(A)\le m$ when we start processing agent $j$. By \Cref{lem:sw-threshold}, $\Phi_j(A)$ does not increase when processing any threshold of agent $j$, and therefore $\Phi_j(A)\le m$ throughout the processing of agent $j$.
\end{proof}

By applying \Cref{lem:sw-potential} to the last agent with positive top value, we can establish \eqref{eq:sw-goal}. Together with the bounds on social welfare in \Cref{lem:sw-scores}, this yields the desired distortion bound.

\begin{proof}[Proof of \Cref{thm:sw-dist}]
If $v_i(\topi(i))=0$ for every agent $i\in N$, then the social welfare of each alternative is $0$ and the distortion is $1$. Otherwise, let $i$ be the last agent with positive top value according to $\prec$, and let $w$ be the alternative returned by the mechanism.

By \Cref{lem:sw-potential}, we have $\Phi_i(A)\le m$ at the end of processing agent $i$. Since the remaining agents have zero top value and thus do not affect the scores, this bound also holds at the end of the mechanism. By the definition of the potential, for every alternative $a\in A$, we have
\begin{align*}
2^{\lambda_iD(a)}
\le\sum_{b\in A}2^{\lambda_iD(b)}
=\Phi_i(A)
\le m.
\end{align*}
By taking the logarithm with base $2$ on both sides, we obtain $\lambda_iD(a)\le\log_2 m$.
Since $\lambda_i>0$, we have
\begin{align*}
D(a)
\le\frac{\log_2 m}{\lambda_i}
\le\frac{\lceil\log_2 m\rceil}{\lambda_i}.
\end{align*}
Let $F_i(a)$ denote the score of alternative $a$ at the start of processing agent $i$. Since the scores never decrease, $F(\topi(i))$ increases by $v_i(\topi(i))$ when processing agent $i$, and $w$ is an alternative of maximum score at the end of the mechanism, we have
\begin{align*}
D(a)
&\le\frac{\lceil\log_2 m\rceil}{\lambda_i}\\
&=\delta\max\left\{v_i(\topi(i)),\max_{b\in A}F_i(b)\right\}\\
&\le\delta F(w).
\end{align*}
Thus, \eqref{eq:sw-goal} holds. Consequently, by \Cref{lem:sw-scores} and the choice of $w$, for every alternative $a\in A$, we have
\begin{align*}
\SW_\bv(a)
&\le (1+2\delta)F(a)+D(a)+\delta F(w)\\
&\le (1+2\delta)F(w)+\delta F(w)+\delta F(w)\\
&=(1+4\delta)F(w)\\
&\le (1+4\delta)\SW_\bv(w).
\end{align*}
This completes the proof.
\end{proof}

\subsection{Number of Queries}
We next bound the number of queries per agent made by our mechanism. To this end, we separately analyze the number of queries made during the expansion and refinement steps over all thresholds of an agent.

\begin{theorem}\label{thm:sw-queries}
For every rational $\delta\in[1/m,1/4]$, the number of queries per agent that Mechanism~\ref{alg:sw-wps} makes is at most
\[\frac{10\lceil\log_2 m\rceil}{\delta}\lceil\log_2(1/\delta)\rceil.\]
\end{theorem}

\begin{proof}
Consider an agent $i$ with $v_i(\topi(i))>0$; note that the mechanism makes only one query to each agent with zero top value. We separately bound the number of queries made during the expansion and refinement steps.

\medskip\noindent\textbf{Expansion queries.}
We first bound the number of successful expansion queries over all thresholds of agent $i$. Observe that, for every alternative $a$, the quantity $D(a)+\delta F(a)$ is initially zero and never decreases. In particular, if $a\in C$, then $F(a)$ increases by $\Delta_{i,\ell}$ and $D(a)$ decreases by $\delta\Delta_{i,\ell}$. Otherwise, $F(a)$ remains unchanged and $D(a)$ does not decrease. Hence, $D(a)\ge-\delta F(a)$ throughout the execution of the mechanism.
Furthermore, by the definition of $\lambda_i$, at the start of processing agent $i$, we have
\begin{align*}
\delta\lambda_i\max\{v_i(\topi(i)),\max_{a\in A}F(a)\}
=\lceil\log_2 m\rceil.
\end{align*}
Hence, $\delta\lambda_i F(a)\le\lceil\log_2 m\rceil$ for every alternative $a\in A$ and $\delta\lambda_i v_i(\topi(i))\le\lceil\log_2 m\rceil$.
Since $C=\{\topi(i)\}$ at this point, the initial potential of $C$ is
\begin{align*}
\Phi_i(C)
&=2^{\lambda_iD(\topi(i))}
\ge 2^{-\delta\lambda_i F(\topi(i))}
\ge 2^{-\lceil\log_2 m\rceil}.
\end{align*}

To bound the number $s$ of successful expansion queries, we analyze how the potential $\Phi_i(C)$ increases and decreases as we process agent $i$.
\begin{itemize}
    \item \textbf{Increase in potential.} The potential of the certified prefix increases whenever an expansion query is successful. In particular, such a query leads to a certified prefix $C'$ with $p(C')\ge 4p(C)$. Since $p(S)\le\Phi_i(S)\le 2p(S)$ for every set $S\subseteq A$, we have
    \begin{align*}
    \Phi_i(C')\ge p(C')\ge 4p(C)\ge 2\Phi_i(C).
    \end{align*}
    Hence, each successful expansion query at least doubles the potential of the certified prefix. Subsequent successful refinement queries further increase this potential by extending the certified prefix, whereas unsuccessful queries leave it unchanged.

    \item \textbf{Decrease in potential.} The potential of the certified prefix can only decrease when we update the scores. In particular, after processing threshold $\tau_{i,\ell}$, the mechanism decreases $D(a)$ by $\delta\Delta_{i,\ell}$ for every alternative $a\in C$, and thus multiplies $\Phi_i(C)$ by $2^{-\delta\lambda_i\Delta_{i,\ell}}$.
\end{itemize}
Since the initial potential of the certified prefix is at least $2^{-\lceil\log_2 m\rceil}$, and the certified prefix is retained when moving from one threshold to the next, by combining the above bounds on the increase and decrease in potential, we obtain that, at the end of processing agent $i$,
\begin{align*}
\Phi_i(C)
&\ge 2^{-\lceil\log_2 m\rceil}\cdot 2^s
\cdot\prod_{\ell=0}^L2^{-\delta\lambda_i\Delta_{i,\ell}}\\
&=2^{s-\lceil\log_2 m\rceil
-\delta\lambda_i\sum_{\ell=0}^L\Delta_{i,\ell}}\\
&=2^{s-\lceil\log_2 m\rceil
-\delta\lambda_i v_i(\topi(i))}\\
&\ge 2^{s-2\lceil\log_2 m\rceil},
\end{align*}
where the second equality follows since $\sum_{\ell=0}^L\Delta_{i,\ell}=v_i(\topi(i))$ and the last inequality follows since $\delta\lambda_i v_i(\topi(i))\le\lceil\log_2 m\rceil$. By \Cref{lem:sw-potential}, we have $\Phi_i(C) \le\Phi_i(A) \le m \le 2^{\lceil\log_2 m\rceil}$. 
Consequently, 
\begin{align*}
    s-2\lceil\log_2 m\rceil \leq \lceil\log_2 m\rceil \Longleftrightarrow s \leq 3\lceil\log_2 m\rceil.
\end{align*}
Since there is at most one unsuccessful expansion query per threshold, the total number of expansion queries is at most $3\lceil\log_2 m\rceil+L+1$.

\medskip\noindent\textbf{Refinement queries.}
At the end of Step 2(b) for threshold $\tau_{i,\ell}$, the certified prefix $C$ cannot be expanded to a prefix of weight at least $4p(C)$, and thus $p(P)<4p(C)$. Hence, $p(P\setminus C)=p(P)-p(C)<3p(C)$. 
Since each refinement query considers a weighted median $b$ of $P\setminus C$, regardless of the query response, only the alternatives in $P\setminus C$ ranked either strictly above or strictly below $b$ remain uncertain. By the definition of a weighted median, the total weight of either set is at most $p(P\setminus C)/2$. Hence, each refinement query reduces the weight of $P\setminus C$ by at least a factor of $2$, while the weight of $C$ does not decrease. Therefore, after $t$ refinement queries, the weight of $P\setminus C$ has decreased by a factor of at least $2^t$, whereas $p(C)$ has not decreased. Consequently,
\begin{align*}
p(P\setminus C)\le 3\cdot 2^{-t}p(C).
\end{align*}
The stopping condition in \eqref{eq:sw-tol} is guaranteed to hold after $t$ refinement queries if
\begin{align*}
3\cdot 2^{-t}p(C)
\le\frac{\delta}{4}2^{-\lceil2\lambda_i\Delta_{i,\ell}\rceil}p(C)
&\Longleftrightarrow 
3\cdot 2^{-t} \le\frac{\delta}{4}2^{-\lceil2\lambda_i\Delta_{i,\ell}\rceil} \\
&\Longleftrightarrow 
t\ge\log_2(12/\delta)+\lceil2\lambda_i\Delta_{i,\ell}\rceil.
\end{align*}
Therefore, the stopping condition is guaranteed to hold after $\left\lceil\log_2(12/\delta)\right\rceil +\lceil2\lambda_i\Delta_{i,\ell}\rceil$
refinement queries, if the refinement step has not already terminated. Hence, this is an upper bound on the number of refinement queries at threshold $\tau_{i,\ell}$.

\medskip\noindent\textbf{Putting everything together.}
By summing the bound on the total number of expansion queries with the bound on the number of refinement queries per threshold, and also accounting for the query to the top-ranked alternative, we obtain that the total number of queries to agent $i$ is at most
\begin{align*}
&1+3\lceil\log_2 m\rceil+(L+1)
+\sum_{\ell=0}^L\left(
\left\lceil\log_2\frac{12}{\delta}\right\rceil
+\lceil2\lambda_i\Delta_{i,\ell}\rceil
\right)\\
&\quad\le 1+3\lceil\log_2 m\rceil
+(L+1)\left(6+\left\lceil\log_2\frac{1}{\delta}\right\rceil\right)
+\frac{2\lceil\log_2 m\rceil}{\delta},
\end{align*}
where the inequality follows since
$\lceil\log_2(12/\delta)\rceil\le 4+\lceil\log_2(1/\delta)\rceil$,
$\lceil2\lambda_i\Delta_{i,\ell}\rceil\le 2\lambda_i\Delta_{i,\ell}+1$,
and
\begin{align*}
\lambda_i\sum_{\ell=0}^L\Delta_{i,\ell}
=\lambda_i v_i(\topi(i))
\le\frac{\lceil\log_2 m\rceil}{\delta}.
\end{align*}
Since $1/m\le\delta\le1/4$, we have $m\ge4$ and $m/\delta\le m^2$. Hence,
\begin{align*}
L+1
&=\left\lceil\frac{\ln(m/\delta)}{\ln(1+\delta)}\right\rceil+1\\
&\le 2+\frac{1+\delta}{\delta}\ln(m/\delta)\\
&\le 2+\frac{2(1+\delta)}{\delta}\lceil\log_2 m\rceil\ln 2\\
&\le\frac{\lceil\log_2 m\rceil}{\delta}
\left(\frac14+\frac52\ln 2\right)\\
&\le\frac{2\lceil\log_2 m\rceil}{\delta},
\end{align*}
where the first inequality follows since $\ln(1+\delta)\ge\delta/(1+\delta)$, the second inequality follows since $m/\delta\le m^2$, the third inequality follows since $\delta\le1/4$ and $\lceil\log_2 m\rceil\ge2$, and the last inequality follows since $1/4+(5/2)\ln 2\le2$.

Furthermore, since $\delta\le1/4$ and $m\ge4$, we have $1+3\lceil\log_2 m\rceil\le\lceil\log_2 m\rceil/\delta$ and $\lceil\log_2(1/\delta)\rceil\ge2$. Consequently, the total number of queries to agent $i$ is at most
\begin{align*}
1+3\lceil\log_2 m\rceil
+(L+1)\left(6+\left\lceil\log_2\frac1\delta\right\rceil\right)
+\frac{2\lceil\log_2 m\rceil}{\delta}
&\le\frac{\lceil\log_2 m\rceil}{\delta}
\left(15+2\left\lceil\log_2\frac1\delta\right\rceil\right)\\
&\le\frac{10\lceil\log_2 m\rceil}{\delta}
\left\lceil\log_2\frac1\delta\right\rceil,
\end{align*}
which completes the proof.
\end{proof}

For $m\ge4$, setting $\delta=1/4$ yields a mechanism that achieves distortion at most $2$ using at most $80\lceil\log_2 m\rceil=O(\log m)$ queries per agent. For $m<4$, we can identify the optimal alternative by simply querying all values. More generally, by combining \Cref{thm:sw-dist,thm:sw-queries}, we obtain the following corollary.

\begin{corollary}\label{cor:sw-log}
For every constant $\varepsilon>0$, there is a deterministic mechanism that achieves distortion at most $1+\varepsilon$ using $O(\log m)$ queries per agent.
\end{corollary}

\begin{proof}
Without loss of generality, suppose that $\varepsilon\in(0,1]$ is rational and set $\delta=\varepsilon/4$. If $m\ge4/\varepsilon$, then by \Cref{thm:sw-dist,thm:sw-queries}, Mechanism~\ref{alg:sw-wps} achieves distortion at most $1+\varepsilon$ using $O(\log m)$ queries per agent. Otherwise, since $m<4/\varepsilon$ is bounded by a constant, we can simply query all values and return an alternative of maximum social welfare.
\end{proof}

\section{Conclusion}
In this work, we resolved the long-standing conjecture that a logarithmic number of queries per agent is necessary and sufficient for deterministic mechanisms to achieve constant distortion in one-sided matching and single-winner voting. For matching, we also obtained a characterization, tight up to constant factors, of the optimal distortion achievable by randomized mechanisms as a function of the number of queries per agent.

Perhaps the most interesting and technically challenging question left open by our work is to obtain a similar characterization for randomized voting mechanisms. In particular, can randomization reduce the number of queries needed to achieve constant distortion in voting, in contrast to what we have shown for matching? More broadly, it would be interesting to extend our results and techniques to other classes of social choice problems, including generalizations of one-sided matching and multiwinner voting.

\bigskip
\noindent  
{\bf Use of Generative AI.} During the preparation of this paper, we used large language models (ChatGPT by OpenAI and Claude by Anthropic) to explore research directions, develop and refine mathematical arguments, identify gaps in proofs, and improve the presentation. All statements and proofs were verified by the authors, who take full responsibility for the correctness, originality, and integrity of the paper.

\bibliographystyle{plainnat}
\bibliography{refs}

\end{document}